\def\be{\begin{equation}}
	\def\ee{\end{equation}}
\def\ba{\begin{array}}
	\def\ea{\end{array}}

\def\mathbi#1{\text{\em #1}}

\documentclass[prl,showpacs,twocolumn,amsmath]{revtex4}
\usepackage{amsmath}
\usepackage{amsfonts}
\usepackage{mathrsfs}
\usepackage{amssymb}
\usepackage{pifont}
\usepackage{epsfig,subfigure,dsfont,amsthm,amsbsy,mathrsfs,amscd}
\usepackage{epstopdf}
\usepackage{bbm}
\usepackage{color}     
\def\qed{\leavevmode\unskip\penalty9999 \hbox{}\nobreak\hfil
	\quad\hbox{\leavevmode  \hbox to.77778em{%
			\hfil\vrule   \vbox to.675em%
			{\hrule width.6em\vfil\hrule}\vrule\hfil}}
	\par\vskip3pt}
\usepackage{leftidx}
\newtheorem{theorem}{Theorem}

\newtheorem{fact}{Fact}

\input amssym.def
\begin{document}
	\title{\large\bf  Quantum State Texture Distillation}
	
	\author{Yiding Wang, Shengyan Ma, Tinggui Zhang$^{\dag}$}
	\affiliation{ School of Mathematics and Statistics, Hainan Normal University, Haikou, 571158, China \\
		$^{\dag}$ Correspondence to tinggui333@163.com}
	
	\bigskip
	\bigskip
	
	\begin{abstract}
	Quantum state texture is a recently introduced resource that quantifies the uniformity of a quantum state’s density matrix in a fixed basis. In this work we establish a complete theory of deterministic quantum state texture distillation under strictly texture-preserving operations. We first prove a necessary and sufficient condition for the deterministic conversion of an arbitrary mixed state into a pure maximal-textured state: such a conversion is possible if and only if the state has no overlap with the unique texture-free state. When this condition is not met, we develop a probabilistic multiple-copy cooperative parallel distillation protocol and derive the expected number of maximally textured states that can be produced from non-ideal inputs. Based on the same necessary and sufficient condition, we then propose a strictly texture-preserving operation based distillation protocol for tensor-product inputs, which deterministically distills one maximally textured target state from each subsystem whose density matrix satisfies that the expectation value on the first basis vector of the texture-free state is zero. Finally, we derive an upper bound on the number of deterministically distillable copies for a finitely textured target state using the resource measure. This bound can be smaller than the number of subsystems and vanishes when the total resource is insufficient to produce even a single copy. Our results provide a full resource-theoretic treatment of quantum state texture distillation, covering both deterministic and probabilistic regimes, and significantly advance the quantum state texture resource theory.
	\end{abstract}
	
	\pacs{04.70.Dy, 03.65.Ud, 04.62.+v} \maketitle
	
	\section{I. Introduction}
    Quantum resource theory provides a unified framework for quantifying and manipulating non-classical features (e.g., entanglement, coherence) in quantum information processing \cite{rhph,chbg2,rchb,aerj,adst,ake,nggr,tbmc,asga,kfbu,fbhk,llss}. Recently, quantum state texture (QST) has been introduced as a basis-dependent resource that characterizes the “roughness” of a quantum state by measuring the uniformity of its density matrix elements, and has shown potential for applications in scenarios such as non-equilibrium magnetic systems and quantum gate identification \cite{fp}. This pioneering work has garnered significant interest and has initiated a line of research on QST \cite{wyd,czzg,rm,yczf,aptk,zhlz,wmcz}. In our previous work \cite{wyd}, we introduced several approaches to quantify the QST, including the trace distance measure and fidelity-induced measures, among others.  Patra et al. \cite{aptk} proved that the difference between the maximum and minimum QST is a valid purity monotone in any dimension and provides a lower bound for existing purity measures. Furthermore, they demonstrated that the QST of the entire ground state or its subsystems can effectively indicate quantum phase transitions in an Ising chain under transverse and longitudinal magnetic fields, thereby offering a robust tool for characterizing quantum criticality. The authors in \cite{zhlz} investigated the dynamics of quantum state texture when two uniformly accelerated atoms interact with a quantized massive scalar field.
    
Although the resource theory of QST has been preliminarily established, one of its central tasks, QST distillation, still lacks systematic research. In contrast, the distillation of quantum entanglement and coherence resources has seen significant progress and relatively mature results in recent years\cite{rhph,ddae,chbd,chbg,kfzw,brrt,br,xybr,rtxy,tzyz,xyhz,awdy,clly,kbus,kfxw,llbr,clld,im,cllc,cllc2,vn,taml}. Their shared core idea is to transform imperfect resource states into purer forms closer to the ideal ones via free operations, thereby enhancing the performance of subsequent quantum tasks. Under the single-shot setting, Fang et al. in \cite{kfxw} developed a general framework for the probabilistic distillation of quantum coherence and established fundamental limits for different classes of free operations. Liu and Zhou \cite{clld}, by introducing the majorization lattice tool, completely characterized the deterministic conversion conditions from mixed states to pure coherent states under strictly incoherent operations, and gave the distillation scheme as well as an expression for the maximum distillable number. However, since the textureless state is the unique uniform superposition state $$|f_1\rangle=\frac{1}{\sqrt{d}}\sum_{i=0}^{d-1}|i\rangle,$$ where $d$ is the dimension of Hilbert space $\mathcal{H}$, and the constraints on free operations differ from those in the coherence case, existing methods for coherence distillation cannot be directly transplanted. Moreover, no results have been reported on deterministic distillation of QST. This paper aims to fill this gap by establishing a complete theory of texture distillation, including the determination of conversion conditions, the construction of explicit protocols, and the analysis of upper bounds on distillable numbers.
    
    The remainder of this paper is organized as follows. In Section II, we briefly introduce the resource theory of QST. In Section III, we present the main results of this work, including the necessary and sufficient conditions for deterministic QST distillation, a probabilistic distillation protocol for many-body input states, a deterministic distillation protocol for many-body input states, and a resource upper bound for deterministic QST distillation. We summarize and discuss our conclusions in the final section.

	\section{II. Quantum state texture resource theory}
	
	Let $\mathcal{H}$ be the Hilbert space of a $d$-dimensional quantum system, with a specific basis denoted by $\{|i\rangle\}$. This basis is chosen according to the physical problem under consideration. If all elements of its density matrix in this basis are equal to $1/d$, the state is called a texture-free state, and we denote it by the symbol $f_1$. In this way, any state different from $f_1$ is defined as a textured state.
	
	In the QST resource theory, the states with maximal texture resources are described by a set of Fourier states, defined as:
	\begin{equation}\label{e1}
		|f_k\rangle=\frac{1}{\sqrt{d}}\sum_{j=1}^{d}\omega_d^{(k-1)(j-1)}|j\rangle,
	\end{equation}
	where $\omega_d=e^{2\pi i/d}$ and $k=2,\dots,d$. Meanwhile, it is easy to verify that $k=1$ corresponds exactly to the textureless state $f_1$. The set $\{|f_k\rangle\}_{k=1}^d$ of orthonormal states forms a Fourier basis in the $d$-dimensional Hilbert space $\mathcal{H}$. To better visualize the resource of QST, we take dimensionality $d=4$ as an example and plot the three-dimensional plots for the texture-free state $|f_1\rangle$ and the maximally textured state $|f_3\rangle$, as shown in Figure 1.
	\begin{figure}[htbp]
		\centering
		\includegraphics[width=0.5\textwidth]{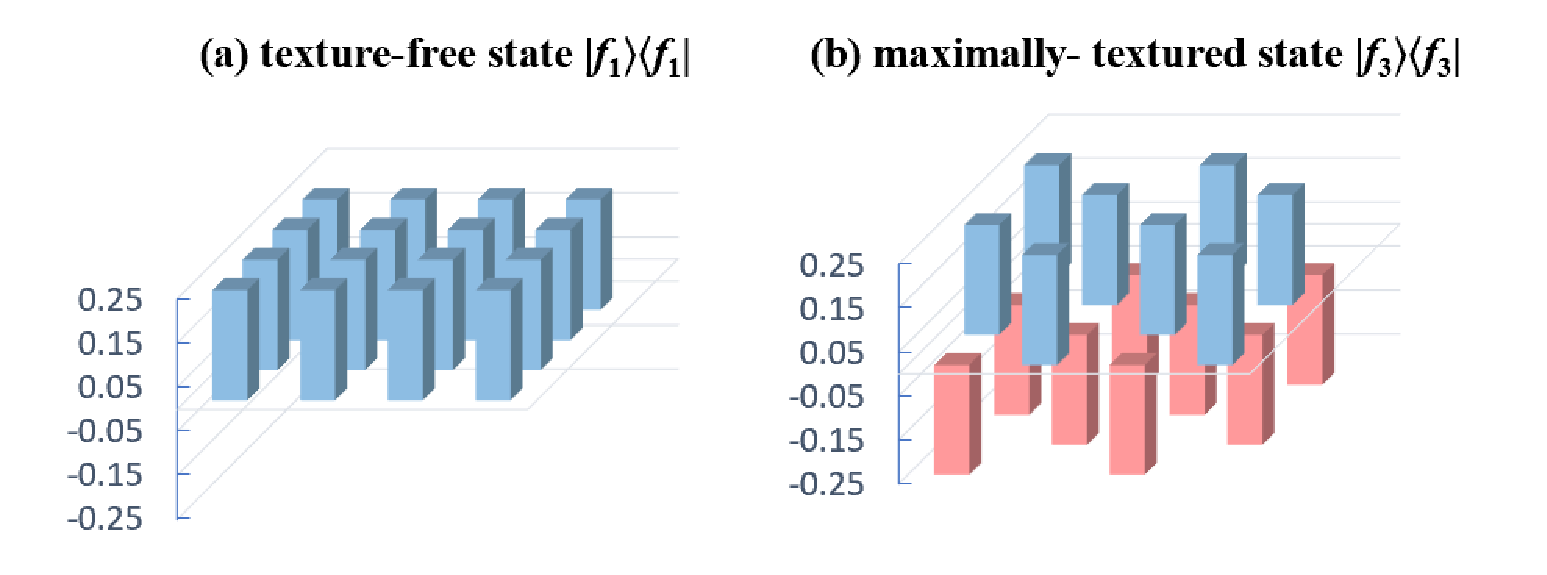}
		\vspace{-2em} \caption{For 4-dimensional quantum systems, Figure 1 (a) shows the three-dimensional plot of the density matrix for the texture-free state $|f_1\rangle$, while (b) shows that for the maximally-textured state $|f_3\rangle$.} \label{Fig.1}
	\end{figure}
	
	A strictly texture-preserving operation(STPO), i.e., the corresponding free operation, is a completely positive trace-preserving (CPTP) map. It can be characterized by a set of Kraus operators: 
	$\Lambda(\rho)=\sum_{n}K_n\rho K_n^\dagger$, where each Kraus operator $K_n$ satisfies $K_n|f_1\rangle\propto|f_1\rangle$ with $\sum_{n}K_n^\dagger K_n=\mathbbm{1}$. This property ensures that the QST resource does not increase under such operations.
	
	Regarding the quantification of QST, various mathematically and physically well-defined measures have been proposed to evaluate this novel quantum resource \cite{fp,wyd,czzg,yczf}. In this work we adopt the quantifier of QST resources defined by Parisio in \cite{fp}:
	\begin{equation}\label{e2}
	\mathfrak{R}(\rho)=-\ln\langle f_1|\rho|f_1\rangle,
	\end{equation}
	where $\mathfrak{R}\in[0,+\infty]$. Note that state rugosity has an important property: for any $\rho=\bigotimes_{i=1}^n\rho_i$, we have
	\begin{equation}\label{e3}
	\mathfrak{R}(\bigotimes_{i=1}^n\rho_i)=\sum_{i=1}^{n}\mathfrak{R}(\rho_i),
	\end{equation}
	where $n$ is the number of subsystems. Eq. (\ref{e3}) implies that state rugosity is additive under the tensor product.
	
	\section{III. Quantum State Texture Distillation}
	
	At the beginning of this subsection, we give a necessary and sufficient condition for a state $\rho$ to be convertible to a pure maximally textured state via STPO.
	\begin{theorem}
	Let $\phi$ be any pure maximally textured state. There exists an STPO $\Lambda$ such that $\Lambda(\rho)=\phi$ if and only if:
	\begin{equation*}
	\langle f_1|\rho|f_1\rangle=0.
	\end{equation*}
	\end{theorem}
	\begin{proof}
	
	We first prove the necessity of the theorem. Suppose there exists an STPO $\Lambda$ such that $\Lambda(\rho)=\phi$. Since $\Lambda$ is STPO, it preserves texture-free state:
		\begin{equation*}
			\Lambda(|f_1\rangle\langle f_1|)=\sum_{n}K_n|f_1\rangle\langle f_1| K_n^\dagger=|f_1\rangle\langle f_1|.
		\end{equation*}
		$|f_1\rangle\langle f_1|$ is a pure state, and pure states are extreme points of the state set, so one has
		\begin{equation}
			K_n|f_1\rangle=q_n|f_1\rangle,\,q_n\in\mathbb{C}.
		\end{equation}
		Noting that $\Lambda(\rho)=\phi=|\phi\rangle\langle\phi|$ and $|\phi\rangle\perp|f_1\rangle$, this means that
		\begin{equation*}
			\begin{split}
				\langle f_1|\phi\rangle\langle\phi|f_1\rangle&=0=\langle f_1|\Lambda(\rho)|f_1\rangle=\sum_{n}\langle f_1|K_n\rho K_n^\dagger|f_1\rangle\\
				&=\sum_{n}\langle K_n^\dagger f_1|\rho|K_n^\dagger f_1\rangle.
			\end{split}
		\end{equation*}
		Since $\rho\geq0$, every term in the above expression is nonnegative. Therefore, each term must vanish:
		\begin{equation}
			\langle K_n^\dagger f_1|\rho|K_n^\dagger f_1\rangle=0,\,\forall n.
		\end{equation}
		This implies that $\rho^{1/2}K_n^\dagger|f_1\rangle=0$ for all $n$.
	
	Next, using the trace-preserving property of STPO and Eq. (4), we have
		\begin{equation*}
			|f_1\rangle=\sum_{n}K_n^\dagger K_n|f_1\rangle=\sum_{n}K_n^\dagger q_n|f_1\rangle=\sum_{n}q_nK_n^\dagger|f_1\rangle.
		\end{equation*}
		Applying $\rho^{1/2}$ to both sides of the above equation gives
		\begin{equation*}
			\rho^{1/2}|f_1\rangle=\sum_{n}q_n\rho^{1/2}K_n^\dagger|f_1\rangle=0.
		\end{equation*} 
		This is equivalent to $\langle f_1|\rho|f_1\rangle=0$.

	Now we prove the sufficiency of the theorem. Let $\langle f_1|\rho|f_1\rangle=0$. Without loss of generality, take $\phi=|f_2\rangle\langle f_2|$. Define the following Kraus operators directly in the Fourier basis:
	\begin{equation}
	K_1=|f_1\rangle\langle f_1|,\,K_k=|f_2\rangle\langle f_k|,\,k=2,\dots,d.
	\end{equation}
    In this way, these operators satisfy:
    \\
    {\bf Completeness:}
    \begin{equation}
    \sum_{k=1}^{d}K_k^\dagger K_k=|f_1\rangle\langle f_1|+\sum_{k=2}^{d}|f_k\rangle\langle f_k|=\mathbbm{1}_{\mathcal{H}}.
    \end{equation}
    \\
    {\bf Free-operation condition:}
    \begin{equation}
    K_1|f_1\rangle=|f_1\rangle,\,K_k|f_1\rangle=|f_2\rangle\langle f_k|f_1\rangle=0.\,(k\geq2)
    \end{equation}
    Finally, we examine the result of the operation. Since $\langle f_1|\rho|f_1\rangle=0$, the $K_1$ branch vanishes, and
    \begin{equation*}
    \begin{split}
    \Lambda(\rho)&=\sum_{k=2}^{d}K_k\rho K_k^\dagger=\sum_{k=2}^{d}|f_2\rangle\langle f_k|\rho|f_k\rangle\langle f_2|\\
    &=|f_2\rangle(\sum_{k=2}^{d}\langle f_k|\rho|f_k\rangle)\langle f_2|\\
    &=|f_2\rangle\langle f_2|.
    \end{split}
    \end{equation*}
    Thus $\rho$ is deterministically converted to $|f_2\rangle$. If the target is another $|f_m\rangle\,(m>2)$, replace $K_k$ by $|f_m\rangle\langle f_k|$.
	\end{proof}
    
    The condition $\langle f_1|\rho|f_1\rangle=0$ can be directly tested by measuring the probability of the projector $f_1$, without full state tomography. Theorem 1 thus provides an experiment-friendly criterion.
    
    Theorem 1 provides the criterion for deterministic distillation. Based on this, the task of QST distillation is divided into  probabilistic and deterministic cases. We first define probabilistic distillation of QST, which can be characterized by the following three basic elements:
    \\
    (i) Distillation target: with nonzero probability, convert the input state $\rho$ into the maximally textured pure state $|f_2\rangle$ (using 
    $|f_2\rangle$ as an example).
    \\
    (ii) Failure is allowed, meaning some measurement outcomes (corresponding to Kraus operators) lead to failure, as long as at least one branch yields the target state with nonzero probability.
    \\
    (iii) Mathematical form: there exists a free operation $\Lambda$ such that for some Kraus operator $K_n$,
    \begin{equation*}
    K_n\rho K_n^\dagger=p_n|f_2\rangle\langle f_2|,\,p_n=\text{Tr}(K_n\rho K_n^\dagger).
    \end{equation*}
    Meanwhile, the other branches are not required to be the target state.
    
   For deterministic distillation, it can also be characterized by the following three basic elements:
    \\
    (i) Distillation target: convert the input state $\rho$ into the target maximally textured pure state $|f_2\rangle$ with probability 1.
    \\
    (ii) Failure is prohibited. The overall output of the operation must exactly equal the target state, with no probabilistic failure branches allowed.
    \\
    (iii) Mathematical form: There exists a free operation $\Lambda$ such that:
    \begin{equation*}
    \Lambda(\rho)=\sum_{n}K_n\rho K_n^\dagger=|f_2\rangle\langle f_2|.
    \end{equation*}
    Based on the above classification, we next construct the corresponding STPO for the two cases of  probabilistic distillation and deterministic distillation, respectively.
    
    \subsection{Probabilistic quantum state texture distillation}
    In this subsection, we propose a probabilistic multiple-copy cooperative parallel distillation protocol (MCDP). Consider a tensor product input of $N=2n$ initial states $\rho_1\otimes\rho_2\otimes\dots\otimes\rho_{2n}$. These states can be pure or mixed, and each can be expanded as:
    \begin{equation*}
    \rho_i=p_i|f_1^{(i)}\rangle\langle f_1^{(i)}|+(1-p_i)f_{\perp}^{(i)},\,p_i\in[0,1],\,i=1,\dots,2n,
    \end{equation*}
    where $|f_1^{(i)}\rangle$ denotes the texture-free state in the $i$-th subspace, and $f_{\perp}^{(i)}$ is a state in the orthogonal complement of $|f_1^{(i)}\rangle$. For a general coherent input, this decomposition is understood after the local projective measurements, which remove coherences between the $|f_1^{(i)}\rangle$ subspace and its orthogonal complement.
    
    These $N$ states are divided into $n$ pairs, denoted as $(A_i,B_i)$ for $i=1,\ldots,n$. Independent joint projective measurements are performed on each pair, with the projection operators defined as:
    \begin{equation*}
    	\begin{split}
    		P_1^{(i)}&=|f_1\rangle\langle f_1|_{A_i}\otimes|f_1\rangle\langle f_1|_{B_i},\\
    		P_2^{(i)}&=|f_1\rangle\langle f_1|_{A_i}\otimes(I-|f_1\rangle\langle f_1|)_{B_i},\\
    		P_3^{(i)}&=(I-|f_1\rangle\langle f_1|)_{A_i}\otimes|f_1\rangle\langle f_1|_{B_i},\\
    		P_4^{(i)}&=(I-|f_1\rangle\langle f_1|)_{A_i}\otimes(I-|f_1\rangle\langle f_1|)_{B_i}.
    	\end{split}
    \end{equation*}
    The measurement outcomes are expressed as an $n$-dimensional vector $\vec{j}=(j_1,j_2,\ldots,j_n)$, where each $j_i\in\{1,2,3,4\}$.
    
    According to the measurement outcomes, we identify all systems in orthogonal states. Specifically,\\
    (i) If $j_i=1$, then neither $A_i$ nor $B_i$ is in an orthogonal state. \\
    (ii) If $j_i=2$, then $B_i$ is in an orthogonal state.\\
    (iii) If $j_i=3$, then $A_i$ is in an orthogonal state.\\
    (iv) If $j_i=4$, then both $A_i$ and $B_i$ are in orthogonal states.
    
    Assume we have obtained $m$ orthogonal states. Their indices are arranged in ascending order to form a list $L=[i_1,i_2,\ldots,i_m]$. Here, we can assume $m$ is even, because if $m$ is odd, we can always discard the last index in the list. This results in an even number of orthogonal states in the list. We then pair them sequentially: $(i_1,i_2), (i_3,i_4),\ldots,(i_{m-1},i_m)$. For notational simplicity, we denote these index pairs as $(C_1,D_1), (C_2,D_2),\ldots,(C_{\frac{m}{2}},D_{\frac{m}{2}})$.
    
    Next, for each pair of systems in orthogonal states, $(C_t,D_t)$ ($t=1,\ldots,\frac{m}{2}$), we perform the Fourier state conversion operation, whose Kraus operators are defined as:
    \begin{equation*}
    	\begin{split}
    		K_{C_t,D_t}^{(k_t,l_t)}&=(|f_{k_t}\rangle\langle f_{k_t}|_{C_t}\otimes|f_1\rangle\langle f_{l_t}|_{D_t}).Q_{C_t,D_t},
    	\end{split}
    \end{equation*}
    where $k_t\in\{1,2,\ldots,d_{C_t}\}$, $l_t\in\{1,2,\ldots,d_{D_t}\}$, and
    \begin{equation*}
    	Q_{C_t,D_t}=(I-|f_1\rangle\langle f_1|)_{C_t}\otimes(I-|f_1\rangle\langle f_1|)_{D_t}.
    \end{equation*}
  For $S\in\{C_t,D_t\}$, let
    	$c_r^{(S)}=\langle f_r|f_{\perp}^{(S)}|f_r\rangle$
    	denote the diagonal matrix elements in the local Fourier basis.
    	The unnormalized output for the branch $(k_t,l_t)$ is
    	\begin{equation*}
    		\begin{split}
    			&K_{C_t,D_t}^{(k_t,l_t)}
    			\bigl(f_{\perp}^{(C_t)}\otimes f_{\perp}^{(D_t)}\bigr)
    			\bigl(K_{C_t,D_t}^{(k_t,l_t)}\bigr)^\dagger \\
    			&\quad =
    			c_{k_t}^{(C_t)}c_{l_t}^{(D_t)}
    			\bigl(|f_{k_t}\rangle\langle f_{k_t}|\bigr)_{C_t}
    			\otimes
    			\bigl(|f_1\rangle\langle f_1|\bigr)_{D_t}.
    		\end{split}
    	\end{equation*}
    	The probability of this branch is $c_{k_t}^{(C_t)}c_{l_t}^{(D_t)}$. The specific procedure of MCDP is shown in Figure 2.
    \begin{figure}[htbp]
    	\centering
    	\includegraphics[width=0.5\textwidth]{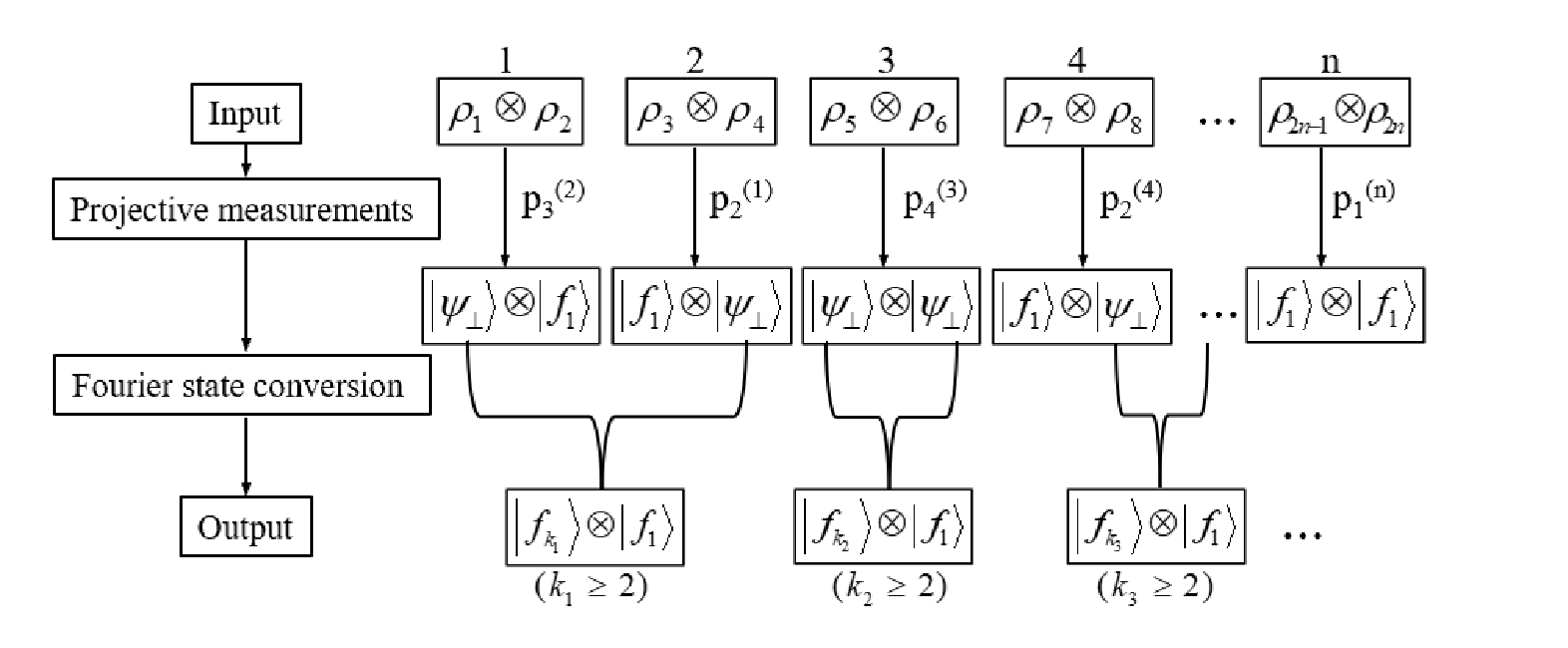}
    	\vspace{-2em} \caption{When the projection measurement result vector is $\vec{j}=(3,2,4,2,\ldots,1)$, the specific procedure of MCDP.} \label{Fig.2}
    \end{figure}
    
    The Kraus operators for the entire multi-copy protocol map $\Lambda$ can be written as:
    \begin{equation}
    	K_{\vec{j},\vec{k},\vec{l}}=(\bigotimes_{t=1}^{\frac{m}{2}}K_{C_t,D_t}^{(k_t,l_t)}).(\bigotimes_{i=1}^n P_{j_i}^{(i)}),
    \end{equation}
    where $\vec{j}=(j_1,j_2,\ldots,j_n)$ is the projective measurement outcomes vector, $\vec{k}=(k_1,k_2,\ldots,k_{\frac{m}{2}}), \vec{l}=(l_1,l_2,\ldots,l_{\frac{m}{2}})$, each $k_t,l_t\in\{1,2,\ldots,d\}$. $(C_t,D_t)$ are the orthogonal state index pairs obtained based on the measurement outcomes $\vec{j}$. For texture-free state and orthogonal state not involved in pairing, they are taken to undergo the identity operator in $\bigotimes_{t=1}^{\frac{m}{2}}K_{C_t,D_t}^{(k_t,l_t)}$. In Appendix A, we prove that MCDP establishes an STPO within the framework of QST resource theory.
    
    Now, we provide the main results of the MCDP. For simplicity, we assume that the two copies in each pair $(A_i,B_i)$ have the same overlap $p_i$. The general case with independent overlaps is discussed after the proof.
    \begin{theorem}
    	For $N=2n$ initial copies, the expected number of maximally textured states produced by the MCDP is $$\sum_{i=1}^{n}(1-p_i)-\frac{1-\prod_{i=1}^{n}(2p_i-1)^2}{4}.$$
    \end{theorem}
    \begin{proof}
    	In fact, the number of orthogonal states, $X_i$, produced by each initial two-copy pair $(A_i,B_i)$ is a random variable that follows the distribution:
    	\begin{small}
    	\begin{equation*}
    		p(X_i=0)=p_i^2, p(X_i=1)=2p_i(1-p_i), p(X_i=2)=(1-p_i)^2.
    	\end{equation*}
    	\end{small}
    	The total number of orthogonal states $Y=\sum_{i=1}^{n}X_i$, with the expectation value $\langle Y\rangle=\sum_{i=1}^{n}2(1-p_i).$
    	 We denote $M=\lfloor \frac{Y}{2}\rfloor$ as the maximum number of feasible pairs, which corresponds to the number of standard Fourier states produced. Note that $\lfloor \frac{Y}{2}\rfloor=\frac{Y-\mathbf{1}\{Y\,\text{is odd}\}}{2}$, where $\mathbf{1}$ is the indicator function. Thus one has
    	\begin{equation}
    		\langle M\rangle=\langle\frac{Y-\mathbf{1}\{Y\,\text{is odd}\}}{2}\rangle=\frac{\langle Y\rangle-p(Y\,\text{is odd})}{2}.
    	\end{equation}
    	To calculate $p(Y\,\text{is odd})$, we first write the probability generating function of $X_i$:
    	\begin{equation*}
    		\begin{split}
    			G_{X_i}(t)=\langle t^{X_i}\rangle&=p_i^2t^0+2p_i(1-p_i)t^1+(1-p_i)^2t^2\\
    			&=(1-p_i)^2t^2+2p_i(1-p_i)t+p_i^2.
    		\end{split}
    	\end{equation*}
    	Since the different $X_i$ are mutually independent, the probability generating function of $Y$ is given by
    	\begin{small}
    	\begin{equation}
    		G_Y(t)=\prod_{i=1}^{n}[G_{X_i}(t)]=\prod_{i=1}^{n}[(1-p_i)^2t^2+2p_i(1-p_i)t+p_i^2].
    	\end{equation}
    	\end{small}
    	The value of the probability generating function at $t=-1$ equals the difference between the probability that the random variable takes an even value and the probability that it takes an odd value. Specially,
    	\begin{equation*}
    		\begin{split}
    			G_Y(-1)&=\sum_{k=0}^{N}(-1)^kp(Y=k)\\
    			&=\sum_{\text{even}\,k}p(Y=k)-\sum_{\text{odd}\,k}p(Y=k)\\
    			&=p(Y\,\text{is even})-p(Y\,\text{is odd}).
    		\end{split}
    	\end{equation*}
    	Combining this with $p(Y\,\text{is even})+p(Y\,\text{is odd})=1$, we can obtain
    	\begin{equation}
    		p(Y\,\text{is odd})=\frac{1-G_Y(-1)}{2}=\frac{1-\prod_{i=1}^{n}(2p_i-1)^2}{2}.
    	\end{equation}
    	Combining Eq. (10) with (12), the expected number of Fourier states produced is:
    	\begin{equation*}
    		\begin{split}
    			\langle M\rangle&=\frac{\langle Y\rangle-p(Y\,\text{is odd})}{2}\\
    			&=\frac{\sum_{i=1}^{n}2(1-p_i)-\frac{1-\prod_{i=1}^{n}(2p_i-1)^2}{2}}{2}\\
    			&=\sum_{i=1}^{n}(1-p_i)-\frac{1-\prod_{i=1}^{n}(2p_i-1)^2}{4}.
    		\end{split}
    	\end{equation*}
    \end{proof}
    If the two copies in the $i$-th pair have overlaps $p_{A_i}$ and $p_{B_i}$, the expected number becomes
    $$\langle M\rangle=\frac{1}{2}\sum_{j=1}^{2n}(1-p_j)-\frac{1-\prod_{j=1}^{2n}(2p_j-1)}{4},$$
    where $p_j$ are the individual overlaps of the $2n$ input copies. When $p_{A_i}=p_{B_i}=p_i$, this reduces to the formula in Theorem 2.

    \subsection{Deterministic quantum state texture distillation}
    Now, we discuss deterministic QST distillation of a finite number of textured states. Specifically, suppose we have $n$ initial textured states $\rho_1, \rho_2,\dots,\rho_n$, which may be the same or different. Deterministic texture distillation is the process of deterministically extracting a maximally textured pure state from these states. We focus on the task of extracting as many Fourier states $f_2$ as possible from the initial state $\rho_1\otimes\rho_2\otimes\cdots\otimes\rho_n$ via STPO, where each $\rho_i$ is a density operator on the Hilbert space $\mathcal{H}_i$. Here, we assume each Hilbert space has dimension $d$ without loss of generality. The final output state is the tensor product of the output states from these subspaces. When all subsystems can be deterministically distilled, the output pure state is $|f_2\rangle^{\otimes n}$. Based on the above results, we can divide the distillation process into the following six steps.
    
    {\bf Step 1.} First, for each $i=1,\dots,n$, we define the texture-free state on that subsystem:
    \begin{equation}\label{e11}
    |f_1^{(i)}\rangle=\frac{1}{\sqrt{d}}\sum_{j=1}^{d}|j^{(i)}\rangle.
    \end{equation}
    According to Theorem 1, we calculate the textureless component
    \begin{equation}\label{e12}
    c_{i,1}=\langle f_1^{(i)}|\rho_i|f_1^{(i)}\rangle=\frac{1}{d}\sum_{j,k=1}^{d}(\rho_i)_{j,k}.
    \end{equation}
    In this step, we determine whether each subsystem contains a textureless component, and then use Theorem 1 to decide whether that subsystem can be deterministically distilled, as well as the overall success probability.
    
    {\bf Step 2.} For each subsystem $i$, we introduce the Fourier basis
    	$|f_k^{(i)}\rangle=F_i|k^{(i)}\rangle$, $k=1,\dots,d$.
    	In the reference basis $\{|j^{(i)}\rangle\}_{j=1}^{d}$, the unitary
    	matrix $F_i$ has entries
    	\begin{equation}\label{e13}
    		(F_i)_{j,k}=\frac{1}{\sqrt{d}}\omega_d^{(k-1)(j-1)},
    		\qquad j,k=1,\dots,d,
    	\end{equation}
    	where $\omega_d=e^{2\pi\mathrm{i}/d}$.
    	The first basis vector $|f_1^{(i)}\rangle$ represents the texture-free
    	state, and the remaining vectors $|f_k^{(i)}\rangle$ for $k\geq 2$
    	represent maximally textured states.
    
    {\bf Step 3.} In this step, we construct a set of Kraus operators for each subsystem, such that they can convert the subsystem's input into either the target state or the textureless state. 
    
    For each $i$, we define the Kraus operators directly in the Fourier basis:
    \begin{equation*}
    K_{i,1}=|f_1^{(i)}\rangle\langle f_1^{(i)}|,\,K_{i,k}=|f_2^{(i)}\rangle\langle f_k^{(i)}|,\,k=2,\dots,d.
    \end{equation*}
    In this way, these operators satisfy:
    \\
    {\bf Completeness:}
    \begin{equation*}
    	\sum_{k=1}^{d}K_{i,k}^\dagger K_{i,k}=|f_1^{(i)}\rangle\langle f_1^{(i)}|+\sum_{k=2}^{d}|f_k^{(i)}\rangle\langle f_k^{(i)}|=\mathbbm{1}_{\mathcal{H}_i}.
    \end{equation*}
    \\
    {\bf Free-operation condition:}
    \begin{equation*}
    	K_{i,1}|f_1^{(i)}\rangle=|f_1^{(i)}\rangle,\,K_{i,k}|f_1^{(i)}\rangle=|f_2^{(i)}\rangle\langle f_k^{(i)}|f_1^{(i)}\rangle=0.\,(k\geq2)
    	\end{equation*}

    {\bf Step 4.} Now, we directly define the Kraus operators constructed in step 3 as the local CPTP map $\Lambda_i$, namely, $\Lambda_i(.)=\sum_{k=1}^{d}K_{i,k}(.)K_{i,k}^\dagger$. Since each Kraus operator satisfies the condition for free operations, the map $\Lambda_i$ is an STPO.
    
    We analyze the action of the STPO $\Lambda_i$ on the input state $\rho_i$:
    	\begin{equation*}
    		\begin{split}
    			\Lambda_i(\rho_i)&=\sum_{k=1}^{d}K_{i,k}\rho_iK_{i,k}^\dagger=c_{i,1}|f_1^{(i)}\rangle\langle f_1^{(i)}|+\sum_{k=2}^{d}K_{i,k}\rho_iK_{i,k}^\dagger\\
    			&=c_{i,1}|f_1^{(i)}\rangle\langle f_1^{(i)}|+\sum_{k=2}^{d}|f_2^{(i)}\rangle\langle f_k^{(i)}|\rho_i|f_k^{(i)}\rangle\langle f_2^{(i)}|\\
    			&=c_{i,1}|f_1^{(i)}\rangle\langle f_1^{(i)}|+(\sum_{k=2}^{d}\langle f_k^{(i)}|\rho_i|f_k^{(i)}\rangle)|f_2^{(i)}\rangle\langle f_2^{(i)}|\\
    			&=c_{i,1}|f_1^{(i)}\rangle\langle f_1^{(i)}|+(1-c_{i,1})|f_2^{(i)}\rangle\langle f_2^{(i)}|,
    		\end{split}
    	\end{equation*}
    	where $c_{i,1}=\langle f_1^{(i)}|\rho_i|f_1^{(i)}\rangle$. When $c_{i,1}=0$, the output is the pure state $|f_2^{(i)}\rangle$.
    
    {\bf Step 5.} We combine the local STPOs of each subsystem via tensor product into an STPO on the total system, achieving parallel QST distillation. The global map is
    \begin{equation}\label{e16}
    \Lambda(.)=\Lambda_1(.)\otimes\Lambda_2(.)\otimes\cdots\otimes\Lambda_n(.),
    \end{equation}
    with Kraus operators 
    \begin{equation}\label{e17}
    \{K_{1,\alpha_1}\otimes K_{2,\alpha_2}\otimes\cdots\otimes K_{n,\alpha_n}\},
    \end{equation}
    where each $\alpha_i$ runs over $1,2,\dots,d$. Completeness follows from the local completeness relations:
    	\begin{equation*}
    		\begin{split}
    			&\sum_{\alpha_1,\dots,\alpha_n}(K_{1,\alpha_1}\otimes\cdots\otimes K_{n,\alpha_n})^\dagger(K_{1,\alpha_1}\otimes\cdots\otimes K_{n,\alpha_n})\\
    			&=\sum_{\alpha_1,\dots,\alpha_n}(K_{1,\alpha_1}^\dagger K_{1,\alpha_1}\otimes\cdots\otimes K_{n,\alpha_n}^\dagger K_{n,\alpha_n})\\
    			&=\bigotimes_{i=1}^n(\sum_{\alpha_i}K_{i,\alpha_i}^\dagger K_{i,\alpha_i})=\bigotimes_{i=1}^n\mathbbm{1}_{\mathcal{H}_i}=\mathbbm{1}_\mathcal{H}.
    		\end{split}
    	\end{equation*}
    	For the free-operation condition, note that each local Kraus operator satisfies
    	\begin{equation}\label{e18}
    		K_{i,1}|f_1^{(i)}\rangle=|f_1^{(i)}\rangle,\,K_{i,k}|f_1^{(i)}\rangle=0.\,(k\geq2)
    	\end{equation}
    	Therefore
    	\begin{equation*}
    		\begin{split}
    			&(K_{1,\alpha_1}\otimes\cdots\otimes K_{n,\alpha_n})|f_1^\text{total}\rangle=\bigotimes_{i=1}^n(K_{i,\alpha_i}|f_1^{(i)}\rangle)\\
    			&=\bigotimes_{i=1}^n(\mu_{i,\alpha_i}|f_1^{(i)}\rangle)=\prod_{i=1}^{n}\mu_{i,\alpha_i}\bigotimes_{i=1}^n|f_1^{(i)}\rangle=\prod_{i=1}^{n}\mu_{i,\alpha_i}|f_1^\text{total}\rangle,
    		\end{split}
    	\end{equation*}
    	where $\mu_{i,1}=1$ and $\mu_{i,k}=0$ for $k\geq2$. Thus the global map is an STPO.
    
    {\bf Step 6.} Finally, we compute the global output state after applying the total map, and interpret its physical meaning.
    \begin{equation*}
    \begin{split}
    \Lambda(\rho)&=\Lambda_1(\rho_1)\otimes\Lambda_2(\rho_2)\otimes\cdots\otimes\Lambda_n(\rho_n)\\
    &=\bigotimes_{i=1}^n[c_{i,1}|f_1^{(i)}\rangle\langle f_1^{(i)}|+(1-c_{i,1})|f_2^{(i)}\rangle\langle f_2^{(i)}|].
    \end{split}
    \end{equation*}
    If $c_{i,1}=0$ for all $i$, then the total output is the pure state $\bigotimes_{i=1}^n|f_2^{(i)}\rangle$. That is to say, in this case, we deterministically distill $n$ target maximally textured states. If any $c_{i,1}>0$, the output is a mixed state. The probability of obtaining the pure state $|f_{s_1}^{(1)}\rangle\otimes\cdots\otimes|f_{s_n}^{(n)}\rangle\,(s_i\in\{1,2\})$ is
    \begin{equation}
    \prod_{i=1}^{n}[c_{i,1}^{2-s_i}(1-c_{i,1})^{s_i-1}].
    \end{equation}
    For the full product input, the overlap with the global texture-free
    	state is $\prod_{i=1}^{n}c_{i,1}$. By Theorem~1, a global deterministic
    	STPO can produce the maximally textured product target if and only if
    	this overlap is zero. Thus the condition is violated only when
    	$c_{i,1}>0$ for every $i$. In the local protocol, the probability of
    	obtaining all $n$ target states is $\prod_{i=1}^{n}(1-c_{i,1})$.

    Now, we study the problem of the maximum distillable number. That is to say, given a finite number of textured input states, the maximum number of target states that can be distilled from them.
    
    For the maximally textured target state, if the input is a tensor product $\rho=\rho_1\otimes\rho_2\otimes\dots\otimes\rho_n$, then according to the necessary and sufficient condition in Theorem 1, a target state can be deterministically extracted from a subsystem $\rho_i$ if and only if $\langle f_1^{(i)}|\rho_i|f_1^{(i)}\rangle=0$. For the local protocol described above, in which each subsystem is processed independently and yields at most one output, the maximum distillable number is the number of subsystems satisfying this condition:
    \begin{equation}\label{e20}
    N_\text{max}=\#\{i|\langle f_1^{(i)}|\rho_i|f_1^{(i)}\rangle=0\}.
    \end{equation}
    If all subsystems satisfy this condition, then $N_\text{max}=n$, and the output is $\bigotimes_{i=1}^n|f_2^{(i)}\rangle$. Then we summarize the above results as Fact 1.
    \begin{fact}
    		For the local protocol in which each input subsystem is independently processed and contributes at most one output, the maximum number of maximally textured target states is
    		\begin{equation*}
    			N_\text{max}=\#\{i|\langle f_1^{(i)}|\rho_i|f_1^{(i)}\rangle=0\}.
    		\end{equation*}
    \end{fact}

    If none of the subsystems satisfy this condition, then no maximally textured state can be deterministically distilled, and we can only obtain a maximally textured state with some probability via a probabilistic scheme. Define the random variable $N_i$ as the number of maximally textured states output by subsystem $i$, then $\mathbbm{E}[N_i]=1-c_{i,1}$. The total number of maximally textured target states output is $N=N_1+N_2+\dots+N_n$. Since the subsystems operate independently, the random variables $N_i$ are mutually independent. Thus the total expectation is linear and can be expressed as:
    \begin{equation}\label{e21}
    \mathbbm{E}[N]=\sum_{i=1}^{n}\mathbbm{E}[N_i]=\sum_{i=1}^{n}(1-c_{i,1}).
    \end{equation}
    
    For the local protocol, the maximum number of maximally textured
    	target states that can be distilled deterministically equals the
    	number of subsystems with $c_{i,1}=0$. However, in practical applications, we sometimes wish to distill pure states with limited texture. In this case, even if the input states contain no textureless component and thus have maximal texture resources, the number of target states that can be extracted in a single operation is still limited by the number of input copies $n$. More generally, if the input states contain a textureless component, the resource is not maximal. We are then interested in the maximum number of target states with limited texture that can be deterministically distilled in the optimal case.
    
    Let the target state $|\phi\rangle$ satisfy $0<|\langle f_1|\phi\rangle|^2<1$. Consider the maximum number of copies of $|\phi\rangle$ that can be distilled from the initial state $\rho=\rho_1\otimes\rho_2\otimes\dots\otimes\rho_n$. By the monotonicity and additivity of the QST measure, we have
    \begin{equation*}
    \mathfrak{R}(\rho)\geq\mathfrak{R}(|\phi\rangle^{\otimes N})=N\mathfrak{R}(|\phi\rangle)=-N\ln|\langle f_1|\phi\rangle|^2.
    \end{equation*}
    This means that $N\leq\frac{\ln\langle f_1|\rho|f_1\rangle}{\ln|\langle f_1|\phi\rangle|^2}$. Furthermore, note that
    \begin{equation*}
    \begin{split}
    \ln\langle f_1|\rho|f_1\rangle&=\ln\langle f_1|\rho_1\otimes\rho_2\otimes\cdots\otimes\rho_n|f_1\rangle\\
    &=\ln\text{Tr}(\rho_1\otimes\rho_2\otimes\cdots\otimes\rho_n\bigotimes_{i=1}^n|f_1^{(i)}\rangle\langle f_1^{(i)}|)\\
    &=\ln\text{Tr}(\bigotimes_{i=1}^n\rho_i|f_1^{(i)}\rangle\langle f_1^{(i)}|)\\
    &=\ln\prod_{i=1}^n\text{Tr}(\rho_i|f_1^{(i)}\rangle\langle f_1^{(i)}|)\\
    &=\sum_{i=1}^{n}\ln\langle f_1^{(i)}|\rho_i|f_1^{(i)}\rangle.
    \end{split}
    \end{equation*}
   The fourth equality holds because the diagonal elements of the Kronecker product are products of the respective diagonal elements. Therefore, for a tensor product input, we have
   \begin{equation}\label{e22}
   	N_\text{max}\leq\lfloor\frac{\sum_{i=1}^{n}\ln\langle f_1^{(i)}|\rho_i|f_1^{(i)}\rangle}{\ln|\langle f_1|\phi\rangle|^2}\rfloor.
   \end{equation}
   Summarizing the above derivation and analysis, we obtain the following conclusion.
   \begin{fact}
   	The maximum number $N_\text{max}$ of the target pure state $|\phi\rangle$ with limited texture that can be deterministically distilled from the initial input state $\rho=\rho_1\otimes\rho_2\otimes\dots\otimes\rho_n$ via STPO satisfies:
    \begin{equation*}
    	N_\text{max}\leq\lfloor\frac{\sum_{i=1}^{n}\ln\langle f_1^{(i)}|\rho_i|f_1^{(i)}\rangle}{\ln|\langle f_1|\phi\rangle|^2}\rfloor.
    \end{equation*}
   \end{fact}
    Eq. (\ref{e22}) provides an upper bound on the number of target states $\phi$ that can be deterministically distilled from the initial state $\rho=\bigotimes_{i=1}^n\rho_i$ via STPO. When there exists an $i$ such that $\langle f_1^{(i)}|\rho_i|f_1^{(i)}\rangle=0$, the resource upper bound gives $N_\text{max}\leq+\infty$. This does not imply, however, that arbitrarily many target states can be converted.” In fact, the achievable $N$ is still constrained by other factors, such as the number of input subsystems and the total dimension. In this case, the resource upper bound does not provide an effective restriction.

    \mathbi{Example.} To intuitively demonstrate the discriminative power of the resource upper bound, we consider the following specific case. Let the subsystem dimension be $d=8$. Define the texture-free state $|f_1\rangle=1/\sqrt{8}\sum_{i=0}^{7}|i\rangle$ and an orthogonal state $f^\perp$ in the orthogonal complement of $|f_1\rangle$. We take the tensor product of five copies of the input state, $\rho_a^{\otimes5}$, where
    \begin{equation*}
    \rho_a=(1-a)|f_1\rangle\langle f_1|+af^\perp,\,a\in[0,0.5].
    \end{equation*}
    Clearly, the parameter $a$ controls the texture strength of the initial state: the larger $a$, the stronger the state texture. We select three pure states with stepwise increasing QST strength as target states, namely:
    \begin{equation*}
    \begin{split}
    &|\phi_\text{W}\rangle=\frac{1}{\sqrt{3}}(|001\rangle+|010\rangle+|100\rangle),\\
    &|\phi_\text{GHZ}\rangle=\frac{1}{\sqrt{2}}(|000\rangle+|111\rangle),\\
    &|\phi_\text{high}\rangle=\frac{1}{\sqrt{8}}|f_1\rangle+\frac{\sqrt{7}}{\sqrt{8}}|f_2\rangle.
    \end{split}
    \end{equation*}
    Then from the resource upper bound (\ref{e22}), we have
    \begin{equation*}
    \begin{split}
    &R_\text{W}=\frac{5\ln\langle f_1|\rho_a|f_1\rangle}{\ln|\langle f_1|\phi_\text{W}\rangle|^2}=-5\log_{\frac{8}{3}}(1-a),\\
    &R_\text{GHZ}=\frac{5\ln\langle f_1|\rho_a|f_1\rangle}{\ln|\langle f_1|\phi_\text{GHZ}\rangle|^2}=-5\log_4(1-a),\\
    &R_\text{high}=\frac{5\ln\langle f_1|\rho_a|f_1\rangle}{\ln|\langle f_1|\phi_\text{high}\rangle|^2}=-5\log_8(1-a).
    \end{split}
    \end{equation*}
    Applying the floor function to the three results above yields the upper bound on the number of deterministically distillable states provided by the resource upper bound.
    
    In Figure 3, we plot $R_\text{W}$, $R_\text{GHZ}$, and $R_\text{high}$ as functions of the parameter $a$. All three resource-based bounds increase with $a$. Furthermore, when $a=0.5$, the resource upper bound gives the following upper bounds on the number of target states that can be deterministically distilled:
    \begin{equation*}
    \begin{split}
    &N_\text{max}^\text{W}\leq\lfloor\frac{3.4657}{0.9808}\rfloor=3,\\
    &N_\text{max}^\text{GHZ}\leq\lfloor\frac{3.4657}{1.3863}\rfloor=2,\\
    &N_\text{max}^\text{high}\leq\lfloor\frac{3.4657}{2.0794}\rfloor=1.
    \end{split}
    \end{equation*}
   These bounds follow from the resource measure. For $a\in[0,0.5]$,
    	let $P=|f_1\rangle\langle f_1|$. Since $\rho_a=(1-a)P+af^\perp$,
    	expanding the tensor product gives
    	\begin{equation*}
    		\rho_a^{\otimes 5}\geq (1-a)^5 P^{\otimes 5}.
    	\end{equation*}
    	For any deterministic STPO $\Lambda$, positivity and
    	$\Lambda(P^{\otimes 5})=P^{\otimes 5}$ imply
    	\begin{equation*}
    		\Lambda(\rho_a^{\otimes 5})\geq (1-a)^5 P^{\otimes 5}.
    	\end{equation*}
    	Tracing out the other four subsystems gives
    	$\sigma\geq (1-a)^5P$ for every single-subsystem output state $\sigma$.
    	Since $(1-a)^5>0$, any pure $\sigma$ satisfying this inequality
    	must have support containing $|f_1\rangle$ and hence must equal $P$.
    	The actual deterministic yield is therefore zero for each of the
    	three target states.
   \begin{figure}[htbp]
    	\centering
    	\includegraphics[width=0.5\textwidth]{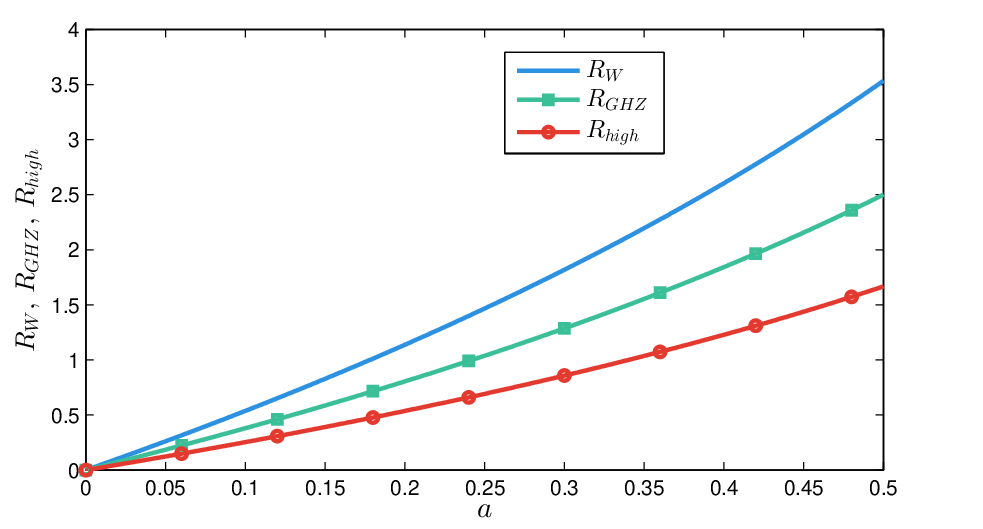}
    	\vspace{-2em} \caption{Upper bounds on the number of deterministically distillable copies, $R_\text{W}$ (blue line) for the W target state, $R_\text{GHZ}$ (green line) for the GHZ target state, and $R_\text{high}$ (red line) for the high‑texture target state, as functions of the initial QST strength parameter $a$.} \label{Fig.4}
    \end{figure}
    
    \subsection{Remark on the nature of deterministic distillation}
    Based on the definition of texture rugosity, any state supported on $\mathcal{H}^{'}=\text{span}\{\lvert f_2\rangle,\dots,\lvert f_d\rangle\}$ has infinite quantum state texture resources. Indeed, similar results hold for other common measures of quantum state texture \cite{wyd}. Therefore, the deterministic distillation protocol essentially operates within this infinite-resource subspace: it transforms arbitrary states into pure maximally textured states by measuring in the Fourier basis and preparing the target state. In this sense, the protocol should more accurately be called a concentration within the infinite-resource subspace, rather than a distillation in the standard resource theory sense, which extracts pure resource states from finite-resource mixed states. We emphasize that this all-or-nothing resource structure is an intrinsic feature of the quantum state texture theory, not a flaw, arising from the uniqueness of the texture-free state and the divergence of texture rugosity on its orthogonal complement.
    
    A natural question is whether one can restore a standard distillation hierarchy on $\mathcal{H}^{'}$ by introducing an additional finite measure that distinguishes mixed states from pure states. Under the STPOs defined in this work, however, no such monotone can exist. Indeed, for any fixed state $\tau$ supported on $\mathcal{H}^{'}$, the map \cite{jadl}
    	\begin{equation}
    		\Gamma_\tau(X)=\text{Tr}(PX)P+\text{Tr}[(I-P)X]\tau,\,P=|f_1\rangle\langle f_1|,
    	\end{equation}
    	is an STPO and maps any state supported on $\mathcal{H}^{'}$ to $\tau$. Hence any two states supported on $\mathcal{H}^{'}$ are freely interconvertible, and every monotone must be constant on $\mathcal{H}^{'}$. The divergence of texture rugosity is therefore a structural consequence of the free operations, not a defect of the measure. To obtain a finer hierarchy on $\mathcal{H}^{'}$, one would need to modify the set of free operations or impose additional constraints. This is left as an open question for future work.

	\section{IV. Conclusions and discussions}
	In this work, we have established a complete theory of QST distillation under STPOs. We first proved a necessary and sufficient condition for the deterministic conversion of an arbitrary mixed state into a pure maximal-textured state: the conversion is possible if and only if the state has no overlap with the unique texture-free state $|f_1\rangle$. This condition is both simple and experimentally accessible, as it only requires measuring the projection probability onto $|f_1\rangle\langle f_1|$. When this condition is not satisfied, we proposed an MCDP and derived the expected number of maximally textured states produced. This protocol bridges the gap between ideal and non-ideal inputs. Based on the same necessary and sufficient condition, we then developed a deterministic distillation protocol for tensor-product inputs $\rho_1\otimes\cdots\otimes\rho_n$. For each subsystem satisfying $\langle f_1^{(i)}|\rho_i|f_1^{(i)}\rangle=0$, the protocol deterministically distills one copy of the target maximal textured state using local STPOs that measure in the Fourier basis and prepare the target state. When all subsystems meet the condition, the output is a product of $n$ pure maximally textured states.	We further derived a general upper bound on the number of deterministically distillable copies when the target state $|\phi\rangle$ is finitely textured, i.e., $0<|\langle f_1|\phi\rangle|^2<1$. This bound is protocol-independent and follows solely from the monotonicity and additivity of the resource measure. It provides a practical criterion for assessing the feasibility of deterministic distillation under limited resources.
    
    The results presented here open several directions for further investigation. One natural extension is to study the asymptotic distillation regime, where one asks for the optimal rate at which maximal-texture states can be extracted from many copies of a given resource state. Additionally, an interesting theoretical possibility is that, by extending the definition of STPO to require both 
   $K_n|f_1\rangle\propto|f_1\rangle$ and $K_n^\dagger|f_1\rangle\propto|f_1\rangle$, the upper bound in Fact 2 might be tightened to an exact expression under this extended definition. However, we note that exploring the consequences of this extension remains an interesting open question for future work.
	
	\bigskip
{\bf Acknowledgments:} ~The authors are grateful to the anonymous referee for their careful review and valuable suggestions. This work is supported by the National Natural Science Foundation of China (NSFC) under Grant No.12564048; the Natural Science Foundation of Hainan Province under Grant No.125RC744; Hainan Province Flexible Talent Introduction Collaborative Innovation Center (Yu Changbin), the specific research fund of The Innovation Platform for Academicians of Hainan Province (No: YSPTZX202407); the Key Laboratory of Data Science and Intelligence Education, Ministry of Education, Hainan Normal University.
.

	\section{Appendix A: MCDP is a free operation}
	\setcounter{equation}{0}
	\renewcommand{\theequation}{A\arabic{equation}}
	We prove that the protocol map $\Lambda$ described by the Kraus operators $\{K_{\vec{j},\vec{k},\vec{l}}\}$ is a CPTP map. First, we demonstrate completeness, i.e.,
	\begin{equation}
		\sum_{\vec{j},\vec{k},\vec{l}}K_{\vec{j},\vec{k},\vec{l}}^\dagger K_{\vec{j},\vec{k},\vec{l}}=I^{\otimes N}.
	\end{equation}
	For a given $\vec{j}$, one has
	\begin{equation*}
		\begin{split}
			\sum_{\vec{k},\vec{l}}K_{\vec{j},\vec{k},\vec{l}}^\dagger K_{\vec{j},\vec{k},\vec{l}}&=\sum_{\vec{k},\vec{l}}P_{\vec{j}}^\dagger(\bigotimes_{t=1}^{\frac{m}{2}}(K_{C_t,D_t}^{(k_t,l_t)})^\dagger)(\bigotimes_{t=1}^{\frac{m}{2}}K_{C_t,D_t}^{(k_t,l_t)})P_{\vec{j}}\\
			&=P_{\vec{j}}^\dagger\bigotimes_{t=1}^{\frac{m}{2}}(\sum_{k_t,l_t=1}^{d}(K_{C_t,D_t}^{(k_t,l_t)})^\dagger K_{C_t,D_t}^{(k_t,l_t)})P_{\vec{j}}\\
			&=P_{\vec{j}}^\dagger(\bigotimes_{t=1}^{\frac{m}{2}}Q_{C_t,D_t})P_{\vec{j}}.
		\end{split}
	\end{equation*}
	where $P_{\vec{j}}=\bigotimes_{i=1}^n P_{j_i}^{(i)}$, and the second equality is due to
	\begin{small}
		\begin{equation*}
			\begin{split}
				&\sum_{k_t,l_t}(K_{C_t,D_t}^{(k_t,l_t)})^\dagger K_{C_t,D_t}^{(k_t,l_t)}=\sum_{k_t,l_t}Q_{C_t,D_t}^\dagger(|f_{k_t}\rangle\langle f_{k_t}|_{C_t}\otimes|f_{l_t}\rangle\langle f_{l_t}|_{D_t})\\
				&Q_{C_t,D_t}=Q_{C_t,D_t}^\dagger(\sum_{k_t}|f_{k_t}\rangle\langle f_{k_t}|_{C_t}\otimes\sum_{l_t}|f_{l_t}\rangle\langle f_{l_t}|_{D_t})Q_{C_t,D_t}\\
				&=Q_{C_t,D_t}^\dagger(I_{C_t}\otimes I_{D_t})Q_{C_t,D_t}=Q_{C_t,D_t}.
			\end{split}
		\end{equation*}
	\end{small}
	Note that for a given $(C_t,D_t)$, both systems in $(C_t,D_t)$ are in the state orthogonal to $f_1$. This implies that $Q_{C_t,D_t}$ and $P_{\vec{j}}$ project onto the subspace of orthogonal states, so we have $Q_{C_t,D_t}P_{\vec{j}}=P_{\vec{j}}$. For systems not participating in pairing, their corresponding positions in $\bigotimes_{t=1}^{\frac{m}{2}}Q_{C_t,D_t}$ are treated as the identity operator. Therefore, we obtain the overall relation:
	\begin{equation*}
		(\bigotimes_{t=1}^{\frac{m}{2}}Q_{C_t,D_t})P_{\vec{j}}=P_{\vec{j}}.
	\end{equation*}
	Substituting this relation into the summation yields
	\begin{small}
		\begin{equation*}
			\begin{split}
				&\sum_{\vec{j},\vec{k},\vec{l}}K_{\vec{j},\vec{k},\vec{l}}^\dagger K_{\vec{j},\vec{k},\vec{l}}=\sum_{\vec{j}}\sum_{\vec{k},\vec{l}}K_{\vec{j},\vec{k},\vec{l}}^\dagger K_{\vec{j},\vec{k},\vec{l}}=\sum_{\vec{j}}P_{\vec{j}}^\dagger(\bigotimes_{t=1}^{\frac{m}{2}}Q_{C_t,D_t})P_{\vec{j}}\\
				&=\sum_{\vec{j}}P_{\vec{j}}^\dagger P_{\vec{j}}=\sum_{\vec{j}}P_{\vec{j}}=\sum_{\vec{j}}\bigotimes_{i=1}^n P_{j_i}^{(i)}=\bigotimes_{i=1}^n\sum_{j_i=1}^4P_{j_i}^{(i)}\\
				&=\bigotimes_{i=1}^n(I_{A_i}\otimes I_{B_i})=I^{\otimes N}.
			\end{split}
		\end{equation*}
	\end{small}
	Furthermore, for any input state $\rho$, the trace of the output state $\Lambda(\rho)$ is
	\begin{equation*}
		\begin{split}
			\text{Tr}[\Lambda(\rho)]&=\text{Tr}[\sum_{\vec{j},\vec{k},\vec{l}}K_{\vec{j},\vec{k},\vec{l}}\,\rho K_{\vec{j},\vec{k},\vec{l}}^\dagger\,]\\
			&=\sum_{\vec{j},\vec{k},\vec{l}}\text{Tr}[K_{\vec{j},\vec{k},\vec{l}}\,\rho K_{\vec{j},\vec{k},\vec{l}}^\dagger\,]\\
			&=\sum_{\vec{j},\vec{k},\vec{l}}\text{Tr}[K_{\vec{j},\vec{k},\vec{l}}^\dagger K_{\vec{j},\vec{k},\vec{l}}\,\rho]\\
			&=\text{Tr}[\sum_{\vec{j},\vec{k},\vec{l}}K_{\vec{j},\vec{k},\vec{l}}^\dagger K_{\vec{j},\vec{k},\vec{l}}\,\rho]\\
			&=\text{Tr}(I^{\otimes N}\rho)\\
			&=1.
		\end{split}
	\end{equation*}
	In summary, $\Lambda$ is a CPTP map.
	
	Now, we prove that the multi-copy protocol map $\Lambda$ preserves the textureless state $f_1$. When the input state is the textureless state $|f_1\rangle^{\otimes N}$, the projection measurement outcomes are necessarily all 1, i.e.,  $P_{\vec{j}}=\bigotimes_{i=1}^{n}P_1^{(i)}=|f_1\rangle\langle f_1|^{\otimes N}$. Since no orthogonal states are present among all post-measurement states, we have $m=0$. This implies that the Fourier state conversion part in the Kraus operator reduces to the identity operator. Therefore, we obtain
	\begin{equation*}
		\begin{split}
			\Lambda(|f_1\rangle^{\otimes N})&=\sum_{\vec{j},\vec{k},\vec{l}}K_{\vec{j},\vec{k},\vec{l}}\,|f_1\rangle\langle f_1|^{\otimes N}K_{\vec{j},\vec{k},\vec{l}}^\dagger\\
			&=\sum_{\vec{k},\vec{l}}K_{\vec{j},\vec{k},\vec{l}}\,|f_1\rangle\langle f_1|^{\otimes N}K_{\vec{j},\vec{k},\vec{l}}^\dagger\\
			&=P_{\vec{j}}|f_1\rangle\langle f_1|^{\otimes N}P_{\vec{j}}^\dagger\\
			&=|f_1\rangle\langle f_1|^{\otimes N}.
		\end{split}
	\end{equation*}
	The above proof and results indicate that the entire multi-copy distillation protocol establishes a free operation within the framework of QST resource theory.

\end{document}